%% file: paper.tex
\documentclass[lettersize,journal]{IEEEtran}
  \usepackage{amsmath,amsfonts}

\usepackage{fancyhdr} %

\usepackage{pifont}

\usepackage{multirow}
\usepackage{tikz}
\usepackage{pgfplots}
\usepackage{graphicx}
\usepackage[table]{xcolor}

\usepackage{etoolbox}
\usepackage{xcolor}

\usepackage{threeparttable}

\newcommand{\selfcite}[2][blue]{%
  \textcolor{#1}{\cite{#2}}%
}

\newcommand{\selfref}[2][blue]{%
  \textcolor{#1}{\ref{#2}}%
}

\newcommand{\SetCaptionSpacing}[2]{%
    \setlength{\abovecaptionskip}{#1}%
    \setlength{\belowcaptionskip}{#2}%
}

\definecolor{selfrowcolor}{RGB}{163,195,182}

\newcommand{\papertitle}{LASER}

\usepackage{tabularx}
\usepackage{array}
\usepackage{booktabs}

  \usepackage{array}
  \usepackage{textcomp}
  \usepackage{stfloats}
  \usepackage{url}
  \usepackage{verbatim}

  \usepackage{graphicx}
  \usepackage{subcaption}
  \usepackage{cite}
  \usepackage{stmaryrd}
  \usepackage{threeparttable}

\usepackage{circledsteps}

  \usepackage{lipsum}
  \usepackage{textcomp}
  \usepackage{pifont}
  \usepackage{multirow}
  \usepackage{amssymb}
  \usepackage{booktabs}
  \usepackage{siunitx}
  \usepackage{circledsteps}
  \usepackage{orcidlink}
  \usepackage{hyperref}
  \hypersetup{
      colorlinks=true,
      linkcolor=blue,
      citecolor=blue,
      urlcolor=blue
  }

  \definecolor{selfrowcolor}{RGB}{163,195,182}

  \usepackage{xcolor}
  \usepackage{empheq}

  \newcommand{\rom}[1]{\uppercase\expandafter{\romannumeral #1\relax}}

\usepackage{algorithm}
\usepackage{algpseudocode}
\usepackage[most]{tcolorbox}

\algrenewcommand\algorithmicrequire{\textbf{Input:}}
\algrenewcommand\algorithmicensure{\textbf{Output:}}
\algrenewcommand\algorithmicreturn{\textbf{return}}

\definecolor{laserLLM}{RGB}{31,92,155}
\definecolor{laserMutation}{RGB}{184,92,0}
\definecolor{laserRTL}{RGB}{28,120,90}
\definecolor{mismatchred}{RGB}{170,40,55}

\usepackage{amsmath,amssymb}
\usepackage{graphicx}
\usepackage{xcolor}
\usepackage{algorithm}
\usepackage{algpseudocode}
\usepackage[most]{tcolorbox}
\usepackage{booktabs}
\usepackage{tabularx}
\usepackage{array}

\begin{document}

  \title{When LLMs Meet SBFL: Combining Semantics and Spectra for RTL Bug Localization}

  \author{Jianan Mu$^{\orcidlink{0000-0001-8513-0792}}$,
  Yuxuan Zou,
  Jiaping Tang,
  Jing Ye$^{\orcidlink{0000-0002-8023-5090}}$,
  Jiaxi Zhang and Huawei Li$^{\orcidlink{0000-0001-8082-4218}}$,~\IEEEmembership{Senior Member,~IEEE}
  \thanks{Jianan Mu, Yuxuan Zou, Jiaping Tang,  Jing Ye,  Huawei Li (State Key Laboratory of Processors) are with the Institute of Computing Technology, Chinese Academy of Sciences, Beijing
  100190, China, and also with the University of Chinese Academy of Sciences, Beijing 100190, China. Jiaxi Zhang (zhangjiaxi@pku.edu.cn) is an independent researcher. Jianan Mu and Yuxuan Zou are co-first authors.}%
  }

  \maketitle
  \pagestyle{plain}

  \input{doc/abstract}

\input{doc/introduction}

  \input{doc/background}

\input{doc/motivation_new}

\input{doc/design}

  \input{doc/evaluation}

  \input{doc/conclusion}

  \bibliographystyle{IEEEtran}
  \bibliography{ref/ref}

  \end{document}

%% file: doc/abstract.tex
\begin{abstract}
Accurately localizing the statements responsible for functional bugs is
essential for efficient debugging of register-transfer-level (RTL)
designs. Spectrum-based fault localization (SBFL) ranks suspicious
statements using execution evidence, but its effectiveness depends
strongly on test-vector quality, and its statistical scores often
cannot distinguish the root cause from structurally related statements.
Large language models (LLMs) provide complementary semantic evidence:
they can precisely identify the buggy statement when their reasoning is
correct, but may produce severe long-tail ranking errors when it fails.
These contrasting characteristics suggest that LLM reasoning and SBFL
should be integrated rather than treated as competing alternatives.
Based on this observation, we propose LASER, a bidirectional framework
in which LLM semantics improve spectrum construction while spectrum
evidence stabilizes LLM reasoning. LASER introduces LLM-guided spectrum
augmentation, which uses semantic guidance from the LLM to configure
heuristic mutations of the bug-revealing test. The resulting
tests are used to construct informative passing and failing execution
spectra. LASER further introduces constraint-aware buggy-statement
reasoning, which uses SBFL suspiciousness as an execution-grounded prior
to constrain LLM-based semantic reranking and suppress unstable
predictions.
We evaluate LASER on 107 bugs from combinational and sequential RTL
designs. LASER achieves a Top-1 accuracy of \(83.2\%\) and a mean first
rank (MFR) of \(8.1\). Compared with LLM Agent, LASER improves Top-1
accuracy by \(15.0\) percentage points. It also achieves
\(2.78\times\) the Top-1 accuracy of the recent SBFL framework. The gains are
particularly pronounced on complex sequential circuits, demonstrating
that combining semantic guidance with execution-grounded constraints
enables more precise and stable RTL bug localization.
\end{abstract}

%% file: doc/introduction.tex
\section{Introduction}
\label{sec:introduction}

Debugging functional bugs in register-transfer-level (RTL) designs is
a time-consuming and labor-intensive process. Bug localization aims to
identify the RTL statement responsible for an observed erroneous
behavior and is a central step in this process. Its accuracy directly
determines how many statements designers must inspect before correcting
the bug. Improving statement-level RTL bug localization is therefore
critical to reducing debugging time and cost.

Recent studies have demonstrated the effectiveness of spectrum-based
fault localization (SBFL) for RTL bug
localization~\cite{Wu_ICCD_2022,Hu_TCAD_2025,Ma_ICCAD_2025,pecker}.
SBFL ranks RTL statements by correlating their execution with passing
and failing test outcomes. Because bug localization is performed after
verification exposes an observable mismatch, spectrum-based RTL
localization typically starts from an available bug-revealing test.
Recent advances improve SBFL by refining suspiciousness ranking~\cite{pecker} and by applying
structure-guided mutation to the initial bug-revealing test to expand
spectrum coverage~\cite{Ma_ICCAD_2025}. Despite these advances, existing
SBFL methods still rely primarily on execution statistics and structural
dependencies, without understanding whether individual statements are
semantically consistent with the intended functionality.

In contrast to SBFL, which reasons primarily from execution statistics
and structural evidence, recent advances in large language models
(LLMs) offer a semantic approach to RTL bug localization. By jointly
analyzing the RTL code, functional specification, and observed erroneous
behavior, an LLM can reason about the intended functionality and identify
statements that are semantically inconsistent with
it~\cite{Yao_DAC_2025_LiK,Ahmad_TODAES_2025_FLAG}. 
Given the powerful semantic capability of LLM, a natural question arises:
\textbf{What will happen when LLM meets SBFL? Can LLM-based reasoning replace SBFL for RTL bug localization?}

\begin{figure}[t]
    \centering
    \includegraphics[width=\linewidth]{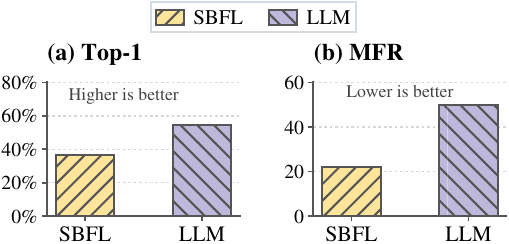}
\caption{When LLMs meet SBFL: the LLM achieves higher Top-1 accuracy, whereas SBFL provides a better
MFR, revealing their complementary localization characteristics.
Top-$K$ measures the proportion of
bugs localized within the first \(K\) candidates, while mean first
rank (MFR) measures the average position of the actual buggy statement.}
    \label{fig:intro_llm_sbfl}
\end{figure}

To answer this question, we compare LLM reasoning with representative SBFL methods on 11 challenging RTL bugs drawn from recent SBFL studies~\cite{Ma_ICCAD_2025,pecker}. As shown in Fig.~\ref{fig:intro_llm_sbfl}, the LLM achieves higher Top-1 accuracy. However, the comparison reverses under mean first rank (MFR): SBFL achieves a substantially better MFR than the LLM. MFR is the rank of the actual buggy statement across the produced  bug ranking list; a lower value is better, with a theoretical minimum of 1 indicating that every bug is localized at Top-1. Thus, a lower MFR means that fewer statements need to be inspected before reaching the actual bug.
Together, these results reveal complementary ranking characteristics. When its semantic interpretation is correct, the LLM can precisely identify the root cause and rank it first. When its reasoning fails, however, it may place the actual bug below many irrelevant statements, resulting in a long-tailed ranking. 
In contrast, SBFL is less precise at Top-1 but more consistently retains the actual bug near the top of the candidate ranking.

This complementarity answers our initial question: the LLM cannot
simply replace SBFL. More importantly, it reframes the problem from
replacement to collaboration: \textbf{how can LLM reasoning and SBFL
be combined so that each compensates for the limitations of the other?}
Our analysis in Section~\ref{sec:challenge_opportunity} identifies two
directions for such bidirectional integration. First, \textbf{SBFL helps
LLM:} spectrum evidence provides an execution-grounded prior that
focuses semantic reasoning on suspicious statements and mitigates
unstable LLM rankings. Second, \textbf{LLM helps SBFL:} LLMs provide semantic understanding and guidance for constructing execution spectra that better capture bug-relevant behaviors, thereby improving SBFL localization accuracy.

To realize this bidirectional integration, we propose
\papertitle{} with two key techniques. First, \emph{LLM-guided spectrum
augmentation} leverages the semantic understanding of LLMs to guide
mutations of the initial bug-revealing test toward functionally relevant
behaviors, thereby constructing informative passing and failing
execution spectra. These augmented spectra improve the discriminative
power of SBFL.
Second, \emph{constraint-aware buggy-statement reasoning} uses the
resulting SBFL ranking as an execution-grounded constraint on LLM-based
semantic reasoning to produce the final statement ranking. Together,
these techniques enable LLM semantics to improve spectrum construction,
while spectrum evidence stabilizes LLM reasoning.
We evaluate LASER on 107 RTL bugs across combinational and
sequential designs. LASER achieves a Top-1 accuracy of \(83.2\%\) and
an MFR of 8.1, substantially outperforming representative SBFL- and
LLM-based methods, particularly on complex sequential designs.
The main contributions of this work are summarized as follows:
\begin{itemize}
\item We empirically identify two complementary opportunities for
integrating LLM reasoning with SBFL: LLM semantics can improve
spectrum construction, while spectrum evidence can stabilize LLM
reasoning.
\item We propose LLM-guided spectrum augmentation, which uses
semantic guidance to steer heuristic mutation and construct informative execution spectra.

\item We introduce constraint-aware buggy-statement reasoning, which
uses spectrum evidence to constrain semantic root-cause analysis
and suppress unstable LLM rankings.

\item We evaluate LASER on 107 RTL bugs and demonstrate substantial
improvements in both localization accuracy and ranking quality over
standalone SBFL- and LLM-based methods.

\end{itemize}

%% file: doc/background.tex
\section{Background and Related Work}
\label{sec:preliminary}

\subsection{RTL Bug Localization and Spectrum-Based Analysis}
\label{sec:related-spectrum}

Bug localization ranks program elements, such as modules, code blocks,
or statements, according to their likelihood of containing the root
cause of an observed failure~\selfcite{Wong_TSE_2016}. Statement-level
localization is particularly valuable for RTL debugging because it
directly reduces the amount of code that designers must inspect. 

RTL bug
localization is typically performed after verification has exposed an
observable mismatch. Accordingly, under the standard localization
setting, the available inputs include the buggy RTL design and a
bug-revealing test \(x_0\) that reproduces the mismatch. An executable
output oracle, such as a reference model, verification testbench, or
golden implementation, is used to determine whether each execution
passes or fails. The oracle provides only the expected outputs required
for identifying observable mismatches; its source code and structural
information are not accessible to the localization method. LLM-based
localization methods additionally use a natural-language functional
specification, which describes the intended design behavior and is
commonly available in the verification flow.

\begin{figure}[t]
\centering
\includegraphics[width=\linewidth]{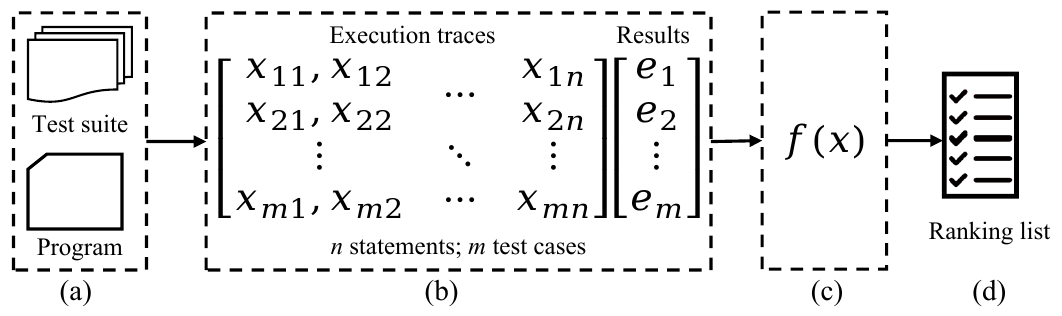}
\caption{Overview of spectrum-based RTL bug localization~\selfcite{pecker}.}
\label{SBFL}
\end{figure}

Spectrum-based fault localization (SBFL) estimates statement
suspiciousness from the execution profiles of passing and failing tests.
Statements frequently executed by failing tests but infrequently
executed by passing tests receive higher suspiciousness scores.
Classical techniques such as Tarantula and Ochiai establish this
statistical foundation~\selfcite{Jones_ICSE_2002,Abreu_TAICPART_2007}.
As illustrated in Fig.~\ref{SBFL}, SBFL collects execution spectra,
associates each spectrum with its test outcome, and ranks the covered
statements using a suspiciousness metric.

Program dependence graphs (PDGs) represent statements as nodes and their
data and control dependencies as directed edges
\selfcite{Ferrante_TOPLAS_1987}. For sequential RTL, register
dependencies additionally capture value propagation across clock
cycles. Combining execution spectra with temporal dependencies helps
determine whether an executed statement could have affected the
mismatched output at the observed cycle.

\textbf{RTL-specific bug localization.}
RTL localization must account for concurrent execution and the temporal
separation between bug activation and failure observation. Symptomatic
localization relates observed failure symptoms to potential RTL root
causes~\selfcite{Pal_VLSID_2016}, while formal approaches use
counterexamples or supportive error traces to narrow suspicious regions
\selfcite{Srinivasan_ICCD_2022,Kumar_TCAD_2022_Aries}. CirFix incorporates
fixed-point fault localization into an automated RTL repair workflow by
tracing output mismatches through assignment dependencies
\selfcite{Ahmad_ASPLOS_2022_CirFix}. VeriBug instead learns execution
semantics from RTL representations and simulation traces to identify
potentially buggy regions~\selfcite{Stracquadanio_DATE_2024}.

\textbf{RTL spectrum construction and refinement.}
Tarsel introduces time-aware spectra by dividing executions into temporal
segments~\selfcite{Wu_ICCD_2022}. Detraque estimates suspiciousness from
dynamic execution traces~\selfcite{Wu_PLOS_2022_Detraque}, while Tartan
uses hardware timing and spectrum-data purification to remove irrelevant
evidence~\selfcite{Wu_TACO_2024_Tartan}. Canal refines the coverage
matrix collected from existing executions through in-time detection,
program slicing, and oversampling of failing coverage samples
\selfcite{Hu_TODAES_2025_Canal}. Thus, Canal performs matrix-level data
augmentation rather than generating and simulating additional RTL test
vectors.

Other approaches enrich localization evidence through mutation or
learning. Kummel evaluates candidate statements through mutation
analysis~\selfcite{Wu_TACO_2024_Kummel}, while Carpel learns relationships
among execution spectra, code context, and buggy statements
\selfcite{Hu_TCAD_2025}. Wit-HW improves spectrum construction by
mutating an available bug-revealing test into passing witnesses whose
execution traces remain close to the original failing trace
\selfcite{Ma_ICCAD_2025}. Its mutation process is primarily guided by
behavioral metrics and trace-level heuristics, without understanding the
functional roles of different input signals and execution stages.
Consequently, a mutation may disrupt initialization, handshaking, or
other protocol-critical operations before reaching the failure-relevant
functionality.

\textbf{Temporal propagation analysis.}
Pecker constructs a temporal dependence graph, estimates propagation
latency, and backtracks from the observed mismatch to potential
activation cycles~\selfcite{pecker}. Concurrent work reconstructs
temporal propagation paths from failure symptoms to potential root
causes through temporal back-tracing
\selfcite{Wu_TCAD_2026_Propagation}. Although these methods provide
reliable structural evidence for sequential RTL, statements in the same
control or propagation region may still exhibit similar execution
behavior and receive similar suspiciousness scores. Spectrum analysis
can therefore identify a stable suspicious region but may struggle to
distinguish the exact buggy statement within that region.

\subsection{LLM-Based RTL Bug Localization}
\label{sec:related-llm}

Large language models provide complementary semantic evidence for RTL
localization. LiK trains an RTL-specific language model to locate
functional bugs from a design specification and an erroneous Verilog
implementation~\selfcite{Yao_DAC_2025_LiK}. FLAG performs test-free
localization by comparing the original RTL with token- and line-level
alternatives generated by an LLM
\selfcite{Ahmad_TODAES_2025_FLAG}. BluesFL extends LLM-based localization
to project-scale processor RTL through functional block partitioning and
instruction-oriented slicing~\selfcite{Liu_arXiv_2026_BluesFL}. It
targets block-level localization in large processor designs, whereas
this paper focuses on statement-level localization by combining semantic
reasoning with dynamic spectrum evidence.

LLMs have also been applied to broader HDL debugging. HDLdebugger
combines generated debugging data, retrieval-augmented generation, and
domain-specific fine-tuning~\selfcite{Yao_TODAES_2025_HDLdebugger},
whereas VeriDebug jointly learns Verilog bug representations and
corrections through contrastive embedding and guided generation
\selfcite{Wang_ICLAD_2025_VeriDebug}. Their primary objective is
end-to-end bug detection or repair rather than execution-grounded
statement ranking.

Overall, spectrum-based and LLM-based localization provide complementary
capabilities: the former offers stable, execution-grounded evidence,
whereas the latter provides fine-grained semantic reasoning. This
complementarity motivates the observations and opportunities discussed
in Section~\ref{sec:challenge_opportunity}.

%% file: doc/motivation_new.tex
\section{Motivation}
\label{sec:challenge_opportunity}

To understand how LLM reasoning and spectrum analysis can be jointly
used for RTL bug localization, we conduct a study on
11 difficult cases reported by Pecker~\selfcite{pecker}. The results
reveal two observations. Although each observation exposes a limitation
of one localization paradigm, it also suggests a direct opportunity to
exploit the complementary capability of the other.

\subsection{Observation 1: Spectrum and LLM Methods Exhibit Complementary Ranking Behavior}

\begin{figure}[h]
\centering
\includegraphics[width=\linewidth]
{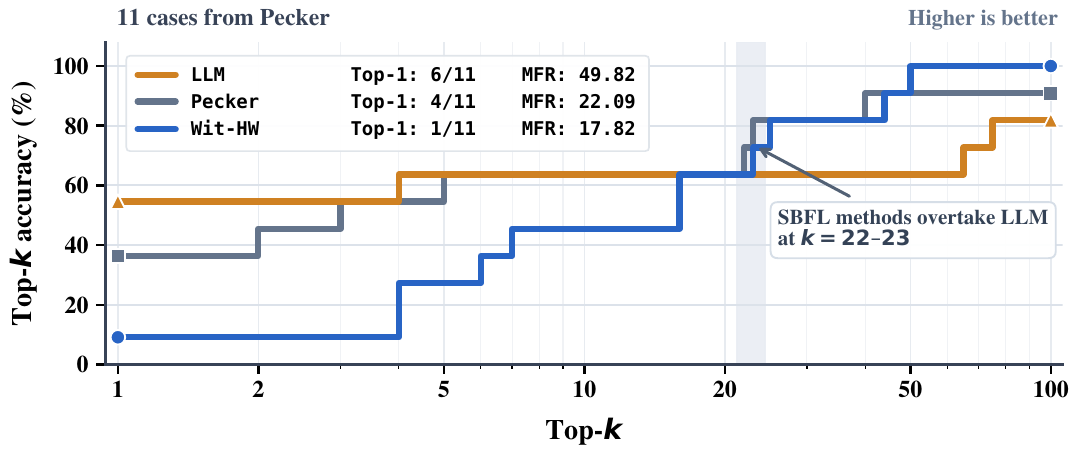}
\caption{Complementary localization behavior of LLM- and spectrum-based
methods.}
\label{fig:ob1}
\end{figure}

\textbf{Key observation.}
LLM- and spectrum-based localization exhibit complementary but
individually incomplete ranking behavior: the LLM is more likely to
pinpoint the buggy statement at Top-1, whereas SBFL tends to keep the
actual bug at a relatively high rank even when it is not ranked first.

Figure~\ref{fig:ob1} compares the LLM with two recent SBFL methods, Pecker
and Wit-HW, on the 11 difficult cases from~\cite{pecker, Ma_ICCAD_2025}. 
The Wit-HW results are
obtained using its publicly released implementation.
The LLM localizes 6 bugs at
Top-1, compared with 4 for Pecker and 1 for Wit-HW. However, its
Top-$K$ accuracy improves slowly as $K$ increases, and its MFR reaches 49.82 (MFR measures the average rank of
the first actual buggy statement, with a lower value indicating a better
average ranking). In contrast, Pecker and Wit-HW achieve lower Top-1
accuracy but substantially lower MFR values of 22.09 and 17.82,
respectively. Thus, when the LLM fails to
identify the bug at Top-1, it may place the actual buggy statement far
down the ranking, whereas SBFL more often retains it at a relatively
high position.

These characteristics arise directly from the evidence used by the two
approaches. LLMs rely on functional semantics and can sharply promote a
specific root-cause statement, but an incorrect semantic interpretation
may cause substantial ranking degradation. SBFL grounds its ranking in
circuit structure and execution traces, which helps retain the bug near
the top of the candidate list; however, statements within the same
control or propagation region often receive similar scores, making it
difficult to identify the exact buggy statement. Consequently, neither
approach alone simultaneously provides high Top-1 precision and a
consistently favorable rank for the actual bug.

\begin{center}
\setlength{\fboxsep}{6pt}
\fbox{\parbox{0.91\linewidth}{
\textbf{Our opportunity: SBFL helps LLM.}
LLM and SBFL are naturally complementary for bug reasoning.
SBFL can provide the LLM with an execution-grounded and
structurally supported reasoning boundary, reducing severe ranking
degradation caused by semantic misinterpretation or reasoning failures.
Within the highly suspicious region identified by SBFL, the LLM can
perform semantic root-cause analysis to distinguish the actual buggy
statement from other structurally related candidates, thereby
compensating for the limited statement-level discrimination of
SBFL.
}}
\end{center}

\subsection{Observation 2: Semantics-Guided Witness Mutation Improves the Effectiveness of SBFL}

\textbf{Key observation.}
Wit-HW demonstrates that mutating an initial bug-revealing test can
broaden spectrum coverage and improve SBFL localization on both
combinational and sequential RTL designs~\selfcite{Ma_ICCAD_2025}.
This result shows that the effectiveness of SBFL depends not only on
the ranking algorithm but also on the quality of the tests used to
construct execution spectra.

\begin{figure}[h]
\centering
\includegraphics[width=\linewidth]{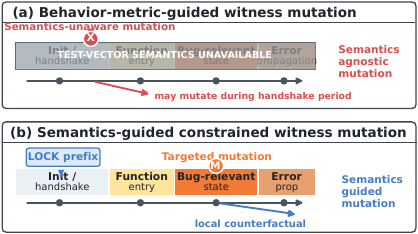}
\caption{(a) Behavior-metric-guided witness mutation.
(b) Semantics-guided constrained witness mutation.}
\label{fig:ob2}
\end{figure}

Existing witness-mutation methods, however, primarily rely on
structural analysis and behavior-level heuristics without understanding
the functional roles of different inputs and execution stages. As
illustrated in Fig.~\ref{fig:ob2}(a), a sequential input may first need
to complete reset, initialization, and handshaking before driving the
state transitions that enter the bug-relevant function. A
semantics-unaware method may perturb arbitrary signals or cycles,
including this protocol-critical prefix, and thereby prevent execution
from reaching the target function.

Such a mutant may be classified as passing merely because it does not
exercise the bug-relevant behavior. Although its trace differs from the
original failing execution, it is not an informative local
counterfactual because the divergence occurs before the target function
is reached, rather than around the conditions that activate or suppress
the bug. Generating many such tests consumes the simulation budget,
forces exploration over a large mutation space, and introduces
irrelevant execution differences. This evidence can dilute the
correlation between the target bug and the observed failure and broaden
the suspicious region produced by SBFL. Therefore, increasing trace
diversity alone does not necessarily improve localization accuracy.

\begin{center}
\setlength{\fboxsep}{6pt}
\fbox{\parbox{0.91\linewidth}{
\textbf{Our opportunity: LLM helps SBFL.}
As illustrated in Fig.~\ref{fig:ob2}(b), the LLM can leverage its
semantic understanding to identify the functional roles of different
input signals and execution stages.
It can then guide mutation toward
signals and cycles related to the target bug and functionality, while
preserving the protocol-dependent prefix, such as reset and initialization,
required to reach the target function.
The heuristic mutation engine
subsequently explores these semantically identified regions to construct
passing and failing executions that provide local counterfactual
contrasts. These bug-relevant witnesses produce more discriminative
execution spectra, thereby improving SBFL localization accuracy.
}}
\end{center}

Together, these observations suggest a direct division of labor: LLM
semantics can improve spectrum construction, while spectrum evidence can
stabilize LLM-based ranking. The next section presents LASER, which
operationalizes this complementary design.

\begin{figure*}[t]
\centering
\includegraphics[width=\linewidth]{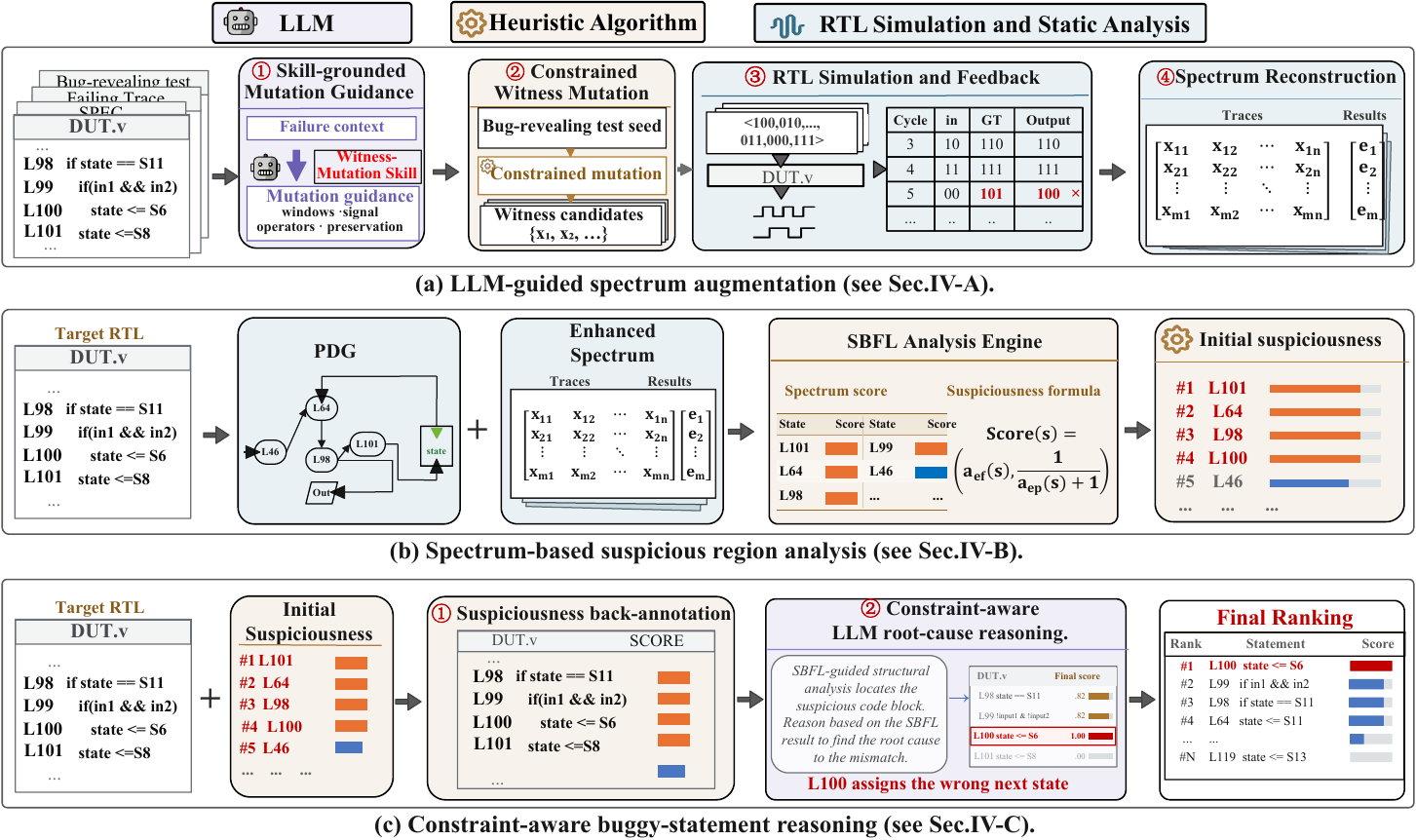}
\caption{Overall Framework of LASER: (a) LLM-guided spectrum augmentation. (b) Spectrum-based suspicious region analysis. (c) Constraint-aware buggy-statement reasoning.}
\label{fig:framework}
\end{figure*}

%% file: doc/design.tex
\section{Design of LASER}
\label{sec:design}

Fig.~\ref{fig:framework} presents the overall design of LASER.
Given a functional specification, a buggy RTL design, an available
bug-revealing test, and its observed failure, LASER performs bug
localization through three stages.
First, as shown in Fig.~\ref{fig:framework}(a), LASER performs
LLM-guided spectrum augmentation. The LLM is invoked to interpret
the failure context and produce structured semantic guidance for
mutating the original test. 
The local heuristic mutation engine translates this guidance
into a mutation configuration, generates witness candidates,
evaluates them through RTL simulation, and reconstructs their
execution traces into cycle-level spectra.
Second, LASER applies the
propagation-aware SBFL analysis to the
reconstructed spectra and a temporal program dependence graph, producing
an execution-grounded statement ranking
(Fig.~\ref{fig:framework}(b)). Finally, the suspiciousness scores are
back-annotated to the RTL code, and the LLM semantically reranks the
primary suspicious statements while retaining limited flexibility to
consider candidates outside this region
(Fig.~\ref{fig:framework}(c)).
Through this bidirectional collaboration, LLM semantics guides the
construction of more informative spectra, while spectrum evidence
provides a stable structural constraint for final LLM reasoning.

\subsection{LLM-Guided Spectrum Augmentation}
\label{sec:spectrum_augmentation}

LASER starts from an available bug-revealing test $\mathbf{x}_0$ and
augments it with locally contrasting passing and failing executions.
To preserve the functional state associated with the observed failure,
LASER protects protocol-critical parts of the original input sequence
and directs mutation toward semantically relevant cycles and signals.
The resulting witnesses provide more discriminative execution evidence
for spectrum-based localization.

As summarized in Algorithm~\ref{alg:llm-guided-mutation}, this stage
consists of four steps. Step~\textcircled{1} invokes the LLM once to
derive structured semantic mutation guidance from the failure context.
Step~\textcircled{2} translates the guidance into a local configuration
and performs constrained heuristic mutation. Step~\textcircled{3}
simulates and classifies the generated candidates and uses execution
feedback for further local exploration. Step~\textcircled{4}
reconstructs the collected traces into cycle-level spectra.

\begin{algorithm}[t]
\caption{LLM-Guided Spectrum Augmentation}
\label{alg:llm-guided-mutation}
\footnotesize
\begin{algorithmic}[1]
\Require Specification $\mathcal{S}$, buggy RTL $\mathcal{D}$,
executable oracle $\mathcal{V}$, bug-revealing test
$\mathbf{x}_0$ with failure observation $(\tau_0,c_0)$,
and mutation-and-simulation budget $B$
\Ensure Reconstructed spectrum set $\mathbb{P}_{\mathrm{rec}}$
\Statex \textbf{Built-in component:}
Witness-mutation skill $\mathcal{K}_{\mathrm{mut}}$

\Statex
\Statex \textbf{Step \textcircled{1}: Skill-Grounded Semantic Guidance}
\State $\mathcal{C}_{\mathrm{fail}}\gets
\langle\mathcal{S},\mathcal{D},\mathbf{x}_0,\tau_0,c_0\rangle$
\Comment{Failure context}
\State $\Pi\gets
\textbf{\textsc{LLMGuide}}
(\mathcal{C}_{\mathrm{fail}},\mathcal{K}_{\mathrm{mut}})$
\Comment{Structured guidance}

\Statex
\Statex \textbf{Step \textcircled{2}: Constrained Witness Mutation}
\State $\Gamma\gets
\textbf{\textsc{ConfigureMutation}}
(\Pi,\mathcal{K}_{\mathrm{mut}},\mathbf{x}_0)$
\Comment{Local configuration}
\State $\mathcal{X}_{\mathrm{mut}}\gets
\textsc{HeuristicMutate}(\mathbf{x}_0,\Gamma)$
\Comment{Witness candidates}

\Statex
\Statex \textbf{Step \textcircled{3}: RTL Simulation and Feedback}
\State $(\mathcal{P},\mathcal{F})\gets
\textbf{\textsc{SimulateWithFeedback}}
(\mathcal{D},\mathcal{V},\mathbf{x}_0,
 \mathcal{X}_{\mathrm{mut}},\Gamma,B)$
\Comment{Simulate, classify, and locally expand}

\Statex
\Statex \textbf{Step \textcircled{4}: Spectrum Reconstruction}
\State $\mathbb{P}_{\mathrm{rec}}\gets
\textbf{\textsc{ReconstructSpectra}}(\mathcal{P},\mathcal{F})$
\Comment{Cycle-level reconstruction}
\State \Return $\mathbb{P}_{\mathrm{rec}}$
\end{algorithmic}
\end{algorithm}

\textbf{\textcircled{1} Skill-grounded semantic mutation guidance.}
Given the available bug-revealing test $\mathbf{x}_0$ and its failure
observation $(\tau_0,c_0)$, this step identifies where and how the
original input sequence should be explored. As shown in Line~1 of
Algorithm~\ref{alg:llm-guided-mutation}, LASER constructs the failure
context
$
\mathcal{C}_{\mathrm{fail}}
=
\langle
\mathcal{S},
\mathcal{D},
\mathbf{x}_0,
\tau_0,
c_0
\rangle
$
from the functional specification, buggy RTL, cycle-level input
sequence, and observed failure. By jointly interpreting this
information, the LLM can reason about the functional roles of different
input signals and execution stages and identify the conditions likely
related to the observed failure.

However, unconstrained natural-language suggestions cannot be directly
consumed by a cycle-level mutation engine. They may contain ambiguous
cycle ranges, unsupported operations, unrecognized signals, or values
that violate signal-width constraints. To provide a well-defined
interface between LLM reasoning and local test mutation, we design a
witness-mutation skill $\mathcal{K}_{\mathrm{mut}}$. The skill describes
the mutation capabilities available to the LLM and constrains its output
to a predefined template. It specifies the fields that the LLM can
produce, the supported mutation operations and their parameters, and
the preservation requirements that can be imposed on the original test
sequence.

In implementation, $\mathcal{K}_{\mathrm{mut}}$ is provided to the LLM
as part of the instruction context. It does not allow the LLM to execute
mutation code. Instead, it requires the LLM to express its semantic
decisions through structured fields that can subsequently be parsed,
validated, and translated into parameters for the local heuristic
mutation engine.

\begin{tcolorbox}[
    colback=laserMutation!5,
    colframe=laserMutation!75!black,
    boxrule=0.6pt,
    arc=0pt,
    left=4pt,
    right=4pt,
    top=3pt,
    bottom=3pt,
    before skip=4pt,
    after skip=4pt
]
\footnotesize
\textbf{Witness-Mutation Skill $\mathcal{K}_{\mathrm{mut}}$}

\begin{itemize}
    \setlength{\itemsep}{1.5pt}
    \setlength{\parskip}{0pt}
    \setlength{\parsep}{0pt}
    \setlength{\topsep}{2pt}

    \item \textbf{Target specification:}
    identify candidate temporal windows and controllable input signals
    and assign their mutation priorities.

    \item \textbf{Mutation configuration:}
    recommend mutation size, exploration probability, supported
    operations, and candidate parameter values.

    \item \textbf{Preservation constraints:}
    protect protocol-critical prefixes, immutable signals, and selected
    cycle--signal positions.

    \item \textbf{Feedback interface:}
    allow subsequent simulation outcomes, trace diversity, and coverage
    novelty to adjust local mutation preferences.
\end{itemize}
\end{tcolorbox}

The first two capability groups describe which parts of the input
sequence should be explored and which operations are preferred.
Preservation constraints describe the regions that the local mutation
engine must not modify. The feedback interface is used later in
Step~\textcircled{3} to refine the local sampling preferences according
to simulation outcomes. Together, these capabilities provide the
semantic control information required by the heuristic mutation engine
without delegating test-vector modification to the LLM.

The skill also exposes a small library of mutation and preservation
operations implemented by local code. Let $x_{t,s}$ denote the value of
signal $s$ at cycle $t$, and let $w_s$ denote its bit width.
Table~\ref{tab:mutation_ops} summarizes the representative operations
used in our implementation.

\begin{table}[h]
\centering
\caption{Representative local operations exposed by
$\mathcal{K}_{\mathrm{mut}}$.}
\label{tab:mutation_ops}

\begingroup
\footnotesize
\setlength{\tabcolsep}{3pt}
\renewcommand{\arraystretch}{1.12}

\begin{tabularx}{\linewidth}{
    @{}
    >{\raggedright\arraybackslash}p{0.34\linewidth}
    >{\raggedright\arraybackslash}X
    @{}
}
\toprule
\textbf{Operation} & \textbf{Action on the test sequence} \\
\midrule

\textsc{Preserve}
&
$(s,t_1,t_2)$: Keep signal $s$ unchanged from cycle $t_1$
through cycle $t_2$.
\\[1.5pt]

\textsc{RandomAssign}
&
$(t,s)$: Assign a uniformly sampled legal value,
$x'_{t,s}\sim\mathcal{U}(0,2^{w_s}-1)$.
\\[1.5pt]

\textsc{BitFlip}
&
$(t,s,k)$: Flip the $k$-th bit of signal $s$ at cycle $t$,
$x'_{t,s}=x_{t,s}\oplus 2^k$.
\\[1.5pt]

\textsc{BoundaryAssign}
&
$(t,s,\mathcal{R}_s)$: Assign a legal boundary value selected
from the range $\mathcal{R}_s$.
\\

\bottomrule
\end{tabularx}
\endgroup
\end{table}

As shown in Line~2 of
Algorithm~\ref{alg:llm-guided-mutation},
\textsc{LLMGuide} jointly interprets the failure context
$\mathcal{C}_{\mathrm{fail}}$ and the interface defined by
$\mathcal{K}_{\mathrm{mut}}$, and produces structured mutation guidance
$\Pi$. The output follows a predefined template containing four types
of information: critical temporal windows, target input signals,
recommended operations and values, and preservation requirements.
Temporal windows and signals may additionally be assigned different
priorities to express the LLM's confidence about their relevance to the
observed failure.

\begin{figure}[t]
\centering
\includegraphics[width=0.8\linewidth]{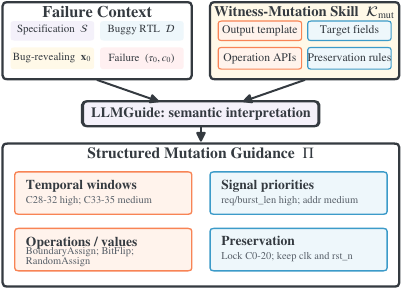}
\caption{Generation of structured semantic mutation guidance in
Step~\textcircled{1}. The LLM interprets the failure context using the
interface defined by the witness-mutation skill and produces
structured guidance $\Pi$ for the local mutation engine.}
\label{fig:policy_generation}
\end{figure}

Importantly, $\Pi$ is neither a generated test sequence nor executable
mutation code. The LLM only specifies the semantic direction of
exploration using the vocabulary defined by
$\mathcal{K}_{\mathrm{mut}}$. 
Fig.~\ref{fig:policy_generation} illustrates the structured guidance
generation process. In this example, the LLM identifies cycles 28--32
as a high-priority window and cycles 33--35 as a medium-priority window.
It assigns high priorities to \texttt{req} and
\texttt{burst\_len} and a medium priority to \texttt{addr}, and
recommends \textsc{BoundaryAssign}, \textsc{BitFlip}, and
\textsc{RandomAssign} as candidate operations. It also specifies that
cycles 0--20 and the signals \texttt{clk} and \texttt{rst\_n} should
be preserved.

\begin{figure}[h]
\centering
\includegraphics[width=0.8\linewidth]{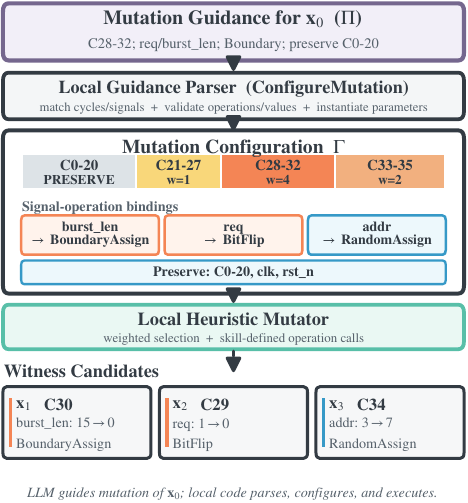}
\caption{Translation of structured guidance into a local mutation
configuration and constrained witness candidates.}
\label{fig:policy_compilation}
\end{figure}

\textbf{\textcircled{2} Constrained witness mutation.}
This step takes the structured mutation guidance $\Pi$ produced in
Step~\textcircled{1} for the target test vector $\mathbf{x}_0$ as
input. The guidance identifies the temporal regions and input signals
to prioritize, recommends suitable mutation operations, and specifies
the portions of $\mathbf{x}_0$ that should remain unchanged. However,
$\Pi$ describes the intended mutation strategy rather than an
executable test vector or mutation program.

As shown in Line~3 of Algorithm~\ref{alg:llm-guided-mutation},
\textsc{ConfigureMutation} serves as a local guidance parser that
instantiates $\Pi$ as the target-vector-specific mutation configuration
$\Gamma$. Fig.~\ref{fig:policy_compilation} illustrates this process.
Based on the interfaces exposed by $\mathcal{K}_{\mathrm{mut}}$, the
parser matches the referenced cycles and signals to controllable
positions in $\mathbf{x}_0$, validates the suggested operations and
values, and translates them into mutation weights, operation bindings,
and preservation settings accepted by the local heuristic mutation
engine. For example, the parser assigns a higher mutation weight to
cycles 28--32, binds \texttt{burst\_len} to
\textsc{BoundaryAssign}, and preserves cycles 0--20 as specified by
the guidance.

As shown in Line~4 of Algorithm~\ref{alg:llm-guided-mutation},
\textsc{HeuristicMutate} subsequently applies the configured local
operations to $\mathbf{x}_0$ and generates the witness candidate set
$\mathcal{X}_{\mathrm{mut}}$. For example,
Fig.~\ref{fig:policy_compilation} shows a candidate generated by
changing \texttt{burst\_len} from 15 to 0 at cycle 30 using
\textsc{BoundaryAssign}. Thus, the LLM provides the semantic direction
of mutation, the local parser instantiates this guidance through the
skill-defined interfaces, and the local heuristic engine performs the
actual test-vector modifications.

\textbf{\textcircled{3} RTL simulation and feedback.}
As shown in Line~5 of Algorithm~\ref{alg:llm-guided-mutation}, the
witness candidates generated in Step~\textcircled{2} are evaluated
through cycle-accurate RTL simulation. The executable oracle
$\mathcal{V}$ provides the expected outputs for comparison, based on
which each valid candidate is classified as passing or failing. For
each valid candidate, its execution trace and, if it fails, the first
mismatch cycle are recorded for subsequent spectrum reconstruction.
Candidates that cannot be executed correctly are discarded. After each
simulation, the outcome is fed back to the local mutation engine, which
further expands the candidate set according to $\Gamma$. The newly
generated candidates are subsequently evaluated in the same manner.
This iterative mutation--simulation process continues until the budget
$B$ is exhausted.

\textbf{\textcircled{4} Spectrum reconstruction.}
As shown in Line~6 of Algorithm~\ref{alg:llm-guided-mutation}, LASER
reconstructs the collected execution traces into the cycle-level
spectrum set $\mathbb{P}_{\mathrm{rec}}$. All passing traces are
retained because they contain no observable mismatch. For each failing
trace, LASER follows Pecker~\selfcite{pecker} and applies
intra-spectrum pruning, retaining only the prefix up to and including
the first output-mismatch cycle. In sequential RTL, once a mismatch
occurs, the erroneous internal state may continue to propagate under
subsequent input stimuli and produce complex downstream behaviors.
Removing these post-mismatch executions reduces the complexity of SBFL
analysis and avoids mixing secondary failure consequences with evidence
associated with the initial failure. The retained traces are represented
as cycle-level spectra, where $x_{ij}$ indicates whether statement $j$
is executed at cycle $i$, and $e_i$ records the corresponding
output-comparison result. 
As shown in Fig.~\ref{fig:framework}(a), the resulting $\mathbb{P}_{\mathrm{rec}}$
provides temporally aligned passing and failing evidence for the
subsequent propagation-aware suspicious-region analysis.

\subsection{Spectrum-Based Suspicious Region Analysis}
\label{sec:suspicious_region}

The enhanced execution spectra produced by the preceding stage are
converted into an initial statement-level suspiciousness ranking using
the propagation-aware SBFL method of Pecker~\cite{pecker}. As shown in
Fig.~\ref{fig:framework}(b), LASER applies its temporal PDG construction
and suspiciousness calculation without modifying the original analysis
procedure. Specifically, statement suspiciousness is represented using
the lexicographic score $\operatorname{Score}(s)=
\left(
a_{\mathrm{ef}}(s),
\frac{1}{a_{\mathrm{ep}}(s)+1}
\right),
$ where \(a_{\mathrm{ef}}(s)\) and \(a_{\mathrm{ep}}(s)\) follow the
definitions in Pecker~\cite{pecker}. Statements are ranked
lexicographically by the two terms in descending order.

The resulting ranking provides execution-grounded structural evidence
for subsequent semantic refinement. It narrows the localization scope
to failure-relevant RTL regions, although statements with similar
execution and propagation behavior may remain difficult to distinguish.
LASER therefore uses the SBFL ranking as a structural constraint rather
than treating it as the final localization result.

\begin{figure}[h]
\centering
\includegraphics[width=\linewidth]
{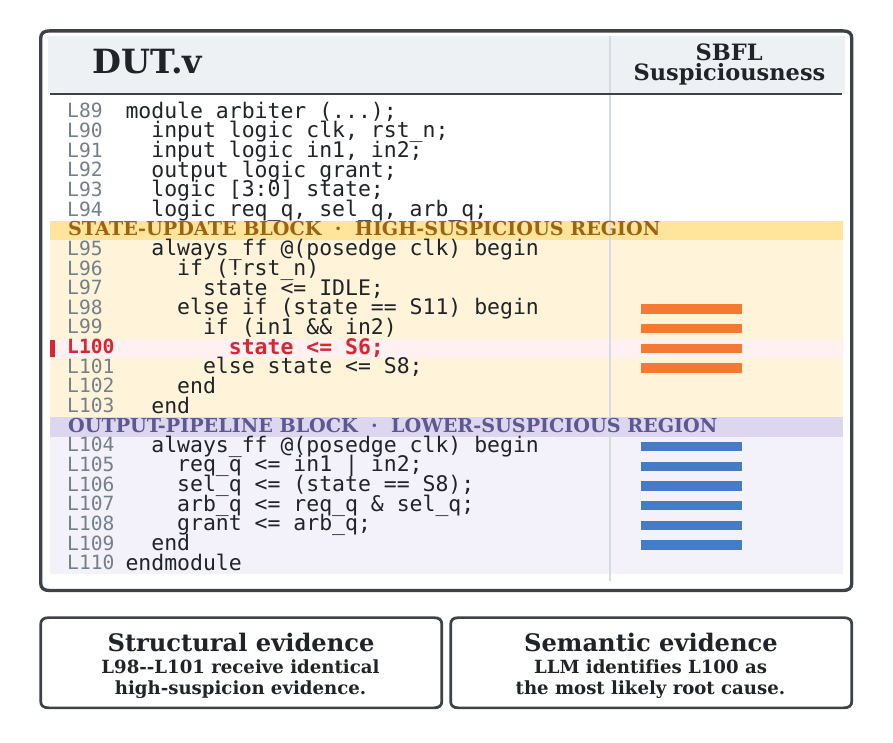}
\caption{Structural--semantic evidence fusion through suspiciousness
back-annotation. Lines~98--101 receive similarly high SBFL
suspiciousness, while semantic reasoning identifies Line~100 as the
most likely root-cause statement.}
\label{fig:RTL_FUSE}
\end{figure}

\subsection{Constraint-Aware Buggy-Statement Reasoning}
\label{sec:gated-reranking}

LASER refines the initial SBFL ranking through constraint-aware
buggy-statement reasoning. As shown in Fig.~\ref{fig:framework}(c),
this stage consists of \textcircled{1} suspiciousness back-annotation
and \textcircled{2} constraint-aware buggy-statement reranking.

\textbf{\textcircled{1} Suspiciousness back-annotation.}
LASER first maps the statement-level SBFL scores obtained in
Section~\ref{sec:suspicious_region} back to the original RTL code.
Each statement is accompanied by an inline suspiciousness annotation,
while the original syntax, hierarchy, and control context are
preserved. The resulting SBFL-annotated RTL is denoted by
$\mathcal{D}_{\mathrm{ann}}$. This representation combines
execution-grounded structural evidence with the RTL semantics required
for root-cause reasoning.

LASER provides $\mathcal{D}_{\mathrm{ann}}$ to the LLM rather than
directly encoding the complete temporal program dependence graph in
the prompt. Back-annotation avoids the context overhead of explicitly
representing the graph and allows suspicious statements to be examined
together with their surrounding branch conditions, data operations,
and state transitions. As illustrated in Fig.~\ref{fig:RTL_FUSE},
Lines~98--101 receive similarly high suspiciousness because they belong
to the same state-update region and exhibit similar execution evidence.
The annotated RTL exposes this structurally suspicious region while
preserving the semantic context needed to distinguish its individual
statements.

\textbf{\textcircled{2} Constraint-aware buggy-statement reranking.}
Algorithm~\ref{alg:constraint-aware-reranking} summarizes this step.
LASER first extracts the Top-$N$ statements from the initial SBFL
ranking as the primary candidate set $\mathcal{C}_{\mathrm{pri}}$
(Line~1). It then constructs the reasoning context $\mathcal{I}$ from
the complete SBFL-annotated RTL, functional specification, observed
failure, and initial SBFL ranking (Line~2). Given $\mathcal{I}$ and
$\mathcal{C}_{\mathrm{pri}}$, LASER invokes the LLM once to perform
constraint-aware semantic reranking (Line~3). The prompt instructs the
LLM to focus on $\mathcal{C}_{\mathrm{pri}}$, while allowing it to
select an external candidate set $\mathcal{C}_{\mathrm{ext}}$
containing at most $M$ statements outside this set. The returned
ranking $\mathcal{R}_{\mathrm{LLM}}$ jointly orders
$\mathcal{C}_{\mathrm{pri}}\cup\mathcal{C}_{\mathrm{ext}}$ according
to their consistency with the functional specification, observed
failure, and SBFL evidence.

\begin{algorithm}[t]
\caption{Constraint-Aware Buggy-Statement Reranking}
\label{alg:constraint-aware-reranking}
\footnotesize
\begin{algorithmic}[1]
\Require SBFL-annotated RTL $\mathcal{D}_{\mathrm{ann}}$,
functional specification $\mathcal{S}$,
observed failure $\mathcal{O}$,
initial SBFL ranking $\mathcal{R}_{\mathrm{SBFL}}$,
and reasoning limits $N$ and $M$
\Ensure Final statement ranking $\mathcal{R}_{\mathrm{final}}$

\State $\mathcal{C}_{\mathrm{pri}}\gets
\operatorname{TopN}(\mathcal{R}_{\mathrm{SBFL}},N)$
\Comment{Primary candidates}

\State $\mathcal{I}\gets
\langle\mathcal{D}_{\mathrm{ann}},\mathcal{S},
\mathcal{O},\mathcal{R}_{\mathrm{SBFL}}\rangle$
\Comment{Reasoning context}

\State $(\mathcal{C}_{\mathrm{ext}},\mathcal{R}_{\mathrm{LLM}})
\gets
\textcolor{laserLLM}{\textbf{\textsc{ConstrainedRerank}}}
(\mathcal{I},\mathcal{C}_{\mathrm{pri}},M)$

\Statex \hspace{\algorithmicindent}
$\operatorname{set}(\mathcal{R}_{\mathrm{LLM}})
=\mathcal{C}_{\mathrm{pri}}\cup\mathcal{C}_{\mathrm{ext}},
\quad |\mathcal{C}_{\mathrm{ext}}|\leq M$

\State $\mathcal{R}_{\mathrm{remain}}\gets
\left[s\in\mathcal{R}_{\mathrm{SBFL}}
\mid s\notin\mathcal{R}_{\mathrm{LLM}}\right]$

\State $\mathcal{R}_{\mathrm{final}}\gets
\mathcal{R}_{\mathrm{LLM}}\mathbin{\Vert}
\mathcal{R}_{\mathrm{remain}}$
\Comment{SBFL fallback}

\State \Return $\mathcal{R}_{\mathrm{final}}$
\end{algorithmic}
\end{algorithm}

The reasoning constraint in Line~3 is incorporated directly into the
LLM prompt rather than implemented by truncating the RTL code or
introducing a separate adequacy decision. The complete annotated RTL
remains available for inspection, but the Top-$N$ statements define
the primary reasoning region. The allowance of at most $M$ external
candidates provides limited flexibility to recover a relevant statement
underestimated by SBFL without turning the process into unconstrained
whole-design reranking.

We use $N=15$ and $M=3$ for all designs without per-design or per-bug
tuning. Thus, the LLM jointly ranks the 15 primary SBFL candidates and
at most three additional statements selected from the remaining RTL.
In the example in Fig.~\ref{fig:RTL_FUSE}, semantic analysis
distinguishes the functional roles of Lines~98--101 and identifies the
next-state assignment at Line~100 as the most likely root cause,
promoting it to the first position.

Finally, as shown in Lines~4--6 of
Algorithm~\ref{alg:constraint-aware-reranking}, statements not included
in $\mathcal{R}_{\mathrm{LLM}}$ are retained in their original SBFL
order and appended to the semantic ranking. In this way, LASER uses
semantic reasoning to distinguish the most plausible root causes while
preserving complete candidate coverage through the execution-grounded
SBFL ranking. The resulting statement ranking constitutes the final
output of LASER and is evaluated in the following section.

%% file: doc/evaluation.tex
\section{Implementation and Evaluation}
\label{sec:implementation}

We evaluate LASER on 107 RTL bugs from 34 designs. We first describe
the implementation, benchmarks, baselines, and evaluation protocol.
We then evaluate the overall localization effectiveness and run-to-run
stability of LASER, analyze its end-to-end runtime, and quantify the
contribution of each proposed component through ablation studies.

\subsection{Experimental Setup}
\label{sec:experimental_setup}

\textbf{Implementation.}
LASER is implemented in Python 3.12. Pyverilog~\cite{pyverilog}
is used to parse the RTL code and construct the temporal program
dependence graph, while Synopsys VCS~\cite{synopsys_vcs} performs
cycle-accurate RTL simulation and collects statement-level execution
traces. All evaluated methods use the same VCS-based simulation and
trace-collection procedure. DeepSeek-V4-Flash~\cite{deepseek_v4} is
accessed through its API to generate structured semantic mutation
guidance and perform final constraint-aware candidate reranking.
All experiments are conducted on a server running Ubuntu 20.04 with
Intel Xeon Platinum 8358P processors.
Following the experimental setting of Wit-HW~\cite{Ma_ICCAD_2025},
we set the mutation-and-simulation budget to \(B=100\) for LASER,
Wit-HW, and all mutation-enabled ablation configurations.

\textbf{Baselines.}
We compare the proposed method with five representative approaches:

\begin{itemize}
    \item \textbf{Carpel}~\selfcite{Hu_TCAD_2025} is a learning-based
hardware bug-localization method that estimates statement
suspiciousness from execution spectra and code context. For each
target bug instance, its model is fitted using the pass/fail execution
traces collected by simulating that instance, following its original
workflow. It does not rely on an offline model trained across
other benchmark designs or bug instances.

\item \textbf{Wit-HW}~\selfcite{Ma_ICCAD_2025} generates additional
witness tests through heuristic mutation to improve hardware
localization. We evaluate its released implementation using the
default mutation configuration and extend it to support
statement-level evaluation using the same VCS-based simulation and
trace-collection procedure as the other methods.

    \item \textbf{Pecker}~\selfcite{pecker} performs propagation-aware
    spectrum analysis for sequential RTL designs and represents the
    structural localization baseline without the proposed LLM-guided
    spectrum augmentation or constrained semantic reranking. We evaluate Pecker using the implementation provided by its authors.

    \item \textbf{LLM Talk} directly asks the LLM to identify suspicious
    RTL statements using the buggy design, functional specification, and
    observed erroneous behavior.

    \item \textbf{LLM Agent} augments LLM reasoning with iterative test
    generation and simulation feedback but does not apply the proposed
    spectrum-based candidate constraints.
\end{itemize}

All methods are evaluated on the same bug instances at statement-level
granularity. The LLM-based approaches use the same underlying model.
All LLM invocations use the DeepSeek-V4-Flash API with the same configuration and inference budget. 
All methods are evaluated using the same VCS-based simulation backend,
executable verification environment, and statement-level trace
collection procedure.

\begin{table}[h]
\centering
\SetCaptionSpacing{0.10cm}{0.10cm}
\caption{Hardware bug localization benchmarks.}
\label{benchmark}
\resizebox{\linewidth}{!}{
\begin{tabular}{c|c|c|c|c|c}
\hline
\multirow{2}{*}{\textbf{Category}} &
\multirow{2}{*}{\textbf{Design}} &
\multirow{2}{*}{\textbf{Size (LOC)}} &
\multicolumn{2}{c|}{\textbf{PDG Size}} &
\multirow{2}{*}{\textbf{\# Bugs}} \\
\cline{4-5}
& & & \textbf{Nodes} & \textbf{Edges} & \\
\hline
\hline

\multirow{2}{*}{Easy}
    & alu
    & 38 & 41 & 77 & 6 \\
\cline{2-6}
    & decoder\_3\_to\_8
    & 33 & 40 & 104 & 6 \\
\hline

\multirow{11}{*}{Medium}
    & arbiter
    & 112 & 109 & 202 & 3 \\
\cline{2-6}
    & counter
    & 54 & 18 & 23 & 2 \\
\cline{2-6}
    & distort
    & 368 & 250 & 479 & 2 \\
\cline{2-6}
    & fsm\_16
    & 130 & 87 & 195 & 4 \\
\cline{2-6}
    & fsm\_full
    & 114 & 75 & 138 & 2 \\
\cline{2-6}
    & hadamard8
    & 493 & 316 & 525 & 7 \\
\cline{2-6}
    & led\_controller
    & 75 & 61 & 102 & 4 \\
\cline{2-6}
    & lshift\_reg
    & 53 & 40 & 77 & 3 \\
\cline{2-6}
    & majority5\_filter32
    & 587 & 322 & 558 & 1 \\
\cline{2-6}
    & maxpool2x2
    & 630 & 344 & 646 & 8 \\
\cline{2-6}
    & xcorr\_delay
    & 325 & 222 & 387 & 5 \\
\hline

\multirow{21}{*}{Hard}
    & chaotic\_stream
    & 1007 & 809 & 1738 & 4 \\
\cline{2-6}
    & conv3x3
    & 1585 & 926 & 1549 & 4 \\
\cline{2-6}
    & dense\_relu
    & 1511 & 821 & 1304 & 1 \\
\cline{2-6}
    & edge\_interval32
    & 1401 & 850 & 1651 & 1 \\
\cline{2-6}
    & fft
    & 615 & 423 & 715 & 2 \\
\cline{2-6}
    & fir\_filter
    & 1214 & 657 & 1056 & 3 \\
\cline{2-6}
    & i2c
    & 642 & 279 & 578 & 3 \\
\cline{2-6}
    & lz4
    & 694 & 467 & 908 & 1 \\
\cline{2-6}
    & matmul4
    & 915 & 468 & 808 & 4 \\
\cline{2-6}
    & matrix\_mul
    & 554 & 381 & 675 & 2 \\
\cline{2-6}
    & median3x3
    & 1095 & 682 & 1340 & 4 \\
\cline{2-6}
    & plateau\_detect32
    & 1845 & 1142 & 2546 & 1 \\
\cline{2-6}
    & pulse\_width32
    & 1712 & 1062 & 2266 & 1 \\
\cline{2-6}
    & reed\_solomon\_decoder
    & 458 & 291 & 554 & 2 \\
\cline{2-6}
    & sdram\_controller
    & 429 & 214 & 340 & 3 \\
\cline{2-6}
    & sha256
    & 389 & 669 & 1035 & 1 \\
\cline{2-6}
    & sha3
    & 373 & 51 & 77 & 3 \\
\cline{2-6}
    & sobel3x3
    & 892 & 539 & 929 & 7 \\
\cline{2-6}
    & sort8
    & 1809 & 939 & 1669 & 4 \\
\cline{2-6}
    & trend\_reversal32
    & 1620 & 1000 & 2049 & 1 \\
\cline{2-6}
    & zero\_cross32
    & 1304 & 799 & 1554 & 2 \\
\hline
\end{tabular}
}
\end{table}

\begin{table*}[t]
\centering
\SetCaptionSpacing{0.10cm}{0.10cm}
\caption{Statement-level hardware bug localization effectiveness.
Comb and Seq denote combinational and sequential designs, respectively.}
\label{overall_cmp}
\resizebox{\linewidth}{!}{
\begin{tabular}{
    c|c|c|c c|c c|c c|c c|c c|c c
}
\midrule
\textbf{Design Type} &
\textbf{Category} &
\textbf{Approach} &
\textbf{Top-1} &
$\%_{\mathrm{Top\text{-}1}}$ &
\textbf{Top-3} &
$\%_{\mathrm{Top\text{-}3}}$ &
\textbf{Top-5} &
$\%_{\mathrm{Top\text{-}5}}$ &
\textbf{Top-10} &
$\%_{\mathrm{Top\text{-}10}}$ &
\textbf{Top-20} &
$\%_{\mathrm{Top\text{-}20}}$ &
\textbf{MFR} &
\textbf{MFR Ratio} \\
\midrule
\midrule

\multirow{6}{*}{\textbf{Comb}} &
\multirow{6}{*}{Easy}
    & Carpel
    & 11 & 91.7\%
    & 11 & 91.7\%
    & 12 & 100.0\%
    & 12 & 100.0\%
    & 12 & 100.0\%
    & 1.3 & 1.3$\times$ \\
& & Wit-HW
    & 7 & 58.3\%
    & 8 & 66.7\%
    & 8 & 66.7\%
    & 9 & 75.0\%
    & 12 & 100.0\%
    & 5.0 & 5.0$\times$ \\
& & Pecker
    & 10 & 83.3\%
    & 11 & 91.7\%
    & 12 & 100.0\%
    & 12 & 100.0\%
    & 12 & 100.0\%
    & 1.3 & 1.3$\times$ \\
& & LLM Talk
    & 11 & 91.7\%
    & 11 & 91.7\%
    & 12 & 100.0\%
    & 12 & 100.0\%
    & 12 & 100.0\%
    & 1.3 & 1.3$\times$ \\
& & LLM Agent
    & 12 & 100.0\%
    & 12 & 100.0\%
    & 12 & 100.0\%
    & 12 & 100.0\%
    & 12 & 100.0\%
    & 1.0 & 1.0$\times$ \\
& & \cellcolor{selfrowcolor}LASER
    & \cellcolor{selfrowcolor}12 & \cellcolor{selfrowcolor}100.0\%
    & \cellcolor{selfrowcolor}12 & \cellcolor{selfrowcolor}100.0\%
    & \cellcolor{selfrowcolor}12 & \cellcolor{selfrowcolor}100.0\%
    & \cellcolor{selfrowcolor}12 & \cellcolor{selfrowcolor}100.0\%
    & \cellcolor{selfrowcolor}12 & \cellcolor{selfrowcolor}100.0\%
    & \cellcolor{selfrowcolor}1.0 & \cellcolor{selfrowcolor}1.0$\times$ \\
\midrule

\multirow{12}{*}{\textbf{Seq}} &
\multirow{6}{*}{Medium}
    & Carpel
    & 2 & 4.9\%
    & 8 & 19.5\%
    & 13 & 31.7\%
    & 19 & 46.3\%
    & 23 & 56.1\%
    & 24.7 & 4.7$\times$ \\
& & Wit-HW
    & 7 & 17.1\%
    & 10 & 24.4\%
    & 17 & 41.5\%
    & 18 & 43.9\%
    & 23 & 56.1\%
    & 26.1 & 4.9$\times$ \\
& & Pecker
    & 9 & 22.0\%
    & 20 & 48.8\%
    & 22 & 53.7\%
    & 23 & 56.1\%
    & 25 & 61.0\%
    & 16.7 & 3.2$\times$ \\
& & LLM Talk
    & 28 & 68.3\%
    & 30 & 73.2\%
    & 30 & 73.2\%
    & 31 & 75.6\%
    & 32 & 78.0\%
    & 23.9 & 4.5$\times$ \\
& & LLM Agent
    & 33 & 80.5\%
    & 35 & 85.4\%
    & 36 & 87.8\%
    & 36 & 87.8\%
    & 36 & 87.8\%
    & 19.8 & 3.7$\times$ \\
& & \cellcolor{selfrowcolor}LASER
    & \cellcolor{selfrowcolor}36 & \cellcolor{selfrowcolor}87.8\%
    & \cellcolor{selfrowcolor}36 & \cellcolor{selfrowcolor}87.8\%
    & \cellcolor{selfrowcolor}36 & \cellcolor{selfrowcolor}87.8\%
    & \cellcolor{selfrowcolor}36 & \cellcolor{selfrowcolor}87.8\%
    & \cellcolor{selfrowcolor}38 & \cellcolor{selfrowcolor}92.7\%
    & \cellcolor{selfrowcolor}5.3 & \cellcolor{selfrowcolor}1.0$\times$ \\
\cline{2-15}

& \multirow{6}{*}{Hard}
    & Carpel
    & 0 & 0.0\%
    & 4 & 7.4\%
    & 6 & 11.1\%
    & 10 & 18.5\%
    & 17 & 31.5\%
    & 73.1 & 6.1$\times$ \\
& & Wit-HW
    & 2 & 3.7\%
    & 6 & 11.1\%
    & 9 & 16.7\%
    & 17 & 31.5\%
    & 25 & 46.3\%
    & 47.0 & 3.9$\times$ \\
& & Pecker
    & 13 & 24.1\%
    & 17 & 31.5\%
    & 20 & 37.0\%
    & 23 & 42.6\%
    & 28 & 51.9\%
    & 41.4 & 3.5$\times$ \\
& & LLM Talk
    & 18 & 33.3\%
    & 19 & 35.2\%
    & 20 & 37.0\%
    & 21 & 38.9\%
    & 24 & 44.4\%
    & 66.9 & 5.6$\times$ \\
& & LLM Agent
    & 28 & 51.9\%
    & 33 & 61.1\%
    & 39 & 72.2\%
    & 40 & 74.1\%
    & 40 & 74.1\%
    & 43.6 & 3.7$\times$ \\
& & \cellcolor{selfrowcolor}LASER
    & \cellcolor{selfrowcolor}41 & \cellcolor{selfrowcolor}75.9\%
    & \cellcolor{selfrowcolor}42 & \cellcolor{selfrowcolor}77.8\%
    & \cellcolor{selfrowcolor}42 & \cellcolor{selfrowcolor}77.8\%
    & \cellcolor{selfrowcolor}43 & \cellcolor{selfrowcolor}79.6\%
    & \cellcolor{selfrowcolor}44 & \cellcolor{selfrowcolor}81.5\%
    & \cellcolor{selfrowcolor}11.9 & \cellcolor{selfrowcolor}1.0$\times$ \\
\midrule

\multirow{6}{*}{\textbf{Overall}}
& \multirow{6}{*}{--}
    & Carpel
    & 13 & 12.1\%
    & 23 & 21.5\%
    & 31 & 29.0\%
    & 41 & 38.3\%
    & 52 & 48.6\%
    & 46.5 & 5.7$\times$ \\
& & Wit-HW
    & 16 & 15.0\%
    & 24 & 22.4\%
    & 34 & 31.8\%
    & 44 & 41.1\%
    & 60 & 56.1\%
    & 34.3 & 4.2$\times$ \\
& & Pecker
    & 32 & 29.9\%
    & 48 & 44.9\%
    & 54 & 50.5\%
    & 58 & 54.2\%
    & 65 & 60.7\%
    & 27.4 & 3.4$\times$ \\
& & LLM Talk
    & 57 & 53.3\%
    & 60 & 56.1\%
    & 62 & 57.9\%
    & 64 & 59.8\%
    & 68 & 63.6\%
    & 43.1 & 5.3$\times$ \\
& & LLM Agent
    & 73 & 68.2\%
    & 80 & 74.8\%
    & 87 & 81.3\%
    & 88 & 82.2\%
    & 88 & 82.2\%
    & 29.7 & 3.7$\times$ \\
& & \cellcolor{selfrowcolor}LASER
    & \cellcolor{selfrowcolor}89 & \cellcolor{selfrowcolor}83.2\%
    & \cellcolor{selfrowcolor}90 & \cellcolor{selfrowcolor}84.1\%
    & \cellcolor{selfrowcolor}90 & \cellcolor{selfrowcolor}84.1\%
    & \cellcolor{selfrowcolor}91 & \cellcolor{selfrowcolor}85.0\%
    & \cellcolor{selfrowcolor}94 & \cellcolor{selfrowcolor}87.9\%
    & \cellcolor{selfrowcolor}8.1 & \cellcolor{selfrowcolor}1.0$\times$ \\
\midrule

\multicolumn{15}{l}{
MFR Ratio denotes the MFR of each method divided by that of LASER
within the same category.
} \\
\multicolumn{15}{l}{
Wit-HW is evaluated using its released implementation with the default
mutation configuration and statement-level localization.
} \\
\end{tabular}
}
\end{table*}

\textbf{Benchmarks.}
As summarized in Table~\selfref{benchmark}, we evaluate
\papertitle{} on benchmarks derived from
Tarsel~\selfcite{Wu_ICCD_2022} and
Wit-HW~\selfcite{Ma_ICCAD_2025}, together with additional RTL designs
collected from public repositories, including GitHub and
OpenCores~\selfcite{opencores}. For the additional designs, functional
bugs are manually injected and independently checked by RTL experts.
Each bug is further validated through simulation to ensure that it can
be activated by an executable test and produces a reproducible
observable mismatch. The known buggy statement is used only as the
ground truth for evaluation and is never exposed to any localization
method. The complete benchmark is
publicly available.\footnote{\url{https://huggingface.co/datasets/SKLP-EDA-LAB/SemSpec-RTL-107}}

The resulting benchmark contains 107 bugs from 34 RTL designs, divided
into three mutually exclusive categories according to circuit type and
temporal debugging complexity. \emph{Easy} contains 12 bugs from two
combinational designs. \emph{Medium} contains 41 bugs from 11 sequential
designs with relatively simple control and temporal behaviors.
\emph{Hard} contains 54 bugs from 21 sequential designs with more
complex state transitions, protocols, or cross-cycle error propagation.
The categories therefore reflect temporal debugging complexity rather
than RTL size alone. Table~\selfref{benchmark} additionally reports the
RTL code size and PDG size of each design. 

Each benchmark instance contains a natural-language functional
specification, a buggy RTL implementation containing one bug, an
executable verification environment, and one validated bug-revealing
test $\mathbf{x}_0$ with its observed failure. Executing
$\mathbf{x}_0$ provides the initial failing trace and first mismatch
cycle used by LASER. Additional test candidates are simulated on the
buggy RTL and classified as passing or failing by comparing their
observable outputs with those returned by the executable oracle. The
oracle is used only for test-outcome labeling; its source code, internal
states, and structural information are not exposed to any localization
method.

We use a controlled input protocol to ensure a fair comparison. All
methods receive the same buggy RTL, bug-revealing test
$\mathbf{x}_0$, observed failure, and executable verification
environment. Wit-HW, Pecker, and Carpel use
$\mathbf{x}_0$ as the initial failing test for their respective
spectrum-based localization procedures. LASER uses the same
$\mathbf{x}_0$ as the seed witness for one-time semantic mutation
guidance and subsequent local mutation. For approaches that support
natural-language reasoning, including LASER, LLM Talk, and LLM Agent,
we additionally provide the same functional specification. The
conventional spectrum-based methods are not provided with the
specification because their released workflows do not accept
natural-language inputs.

\textbf{Evaluation metrics.}
We use Top-$K$ and Mean First Rank (MFR) to evaluate localization
effectiveness. Top-$K$~\selfcite{Kochhar_2016_topk} denotes the number
of bug instances for which the first buggy statement appears among the
first \(K\) ranked candidates. Following existing hardware localization
studies~\selfcite{Wu_ICCD_2022,Hu_TCAD_2025,Ma_ICCAD_2025}, we report
\(K \in \{1,3,5,10,20\}\).
MFR  measures the average rank of the first buggy
statement: $
\mathrm{MFR}
=
\frac{1}{N}
\sum_{i=1}^{N}
\operatorname{rank}_{i},
$ where \(N\) is the number of evaluated bugs and
\(\operatorname{rank}_{i}\) is the rank of the first buggy statement
for the \(i\)-th bug. Larger Top-$K$ values and smaller MFR values
indicate better localization.

Because LLM inference is stochastic, we independently execute each
LLM-based approach, including LLM Talk, LLM Agent, and LASER, five
times under the same model configuration and per-run inference budget.
Top-$K$ and MFR are first computed separately for each run and then
averaged across the five runs. Table~\selfref{overall_cmp} reports the
mean results. For readability, the mean Top-$K$ case counts of the
LLM-based approaches are rounded to the nearest integer, together with
the corresponding percentages. Table~\selfref{tab:llm_stability}
additionally reports the sample standard deviations on the Hard cases
to characterize run-to-run variability.

\subsection{Overall Localization Effectiveness}
\label{sec:overall-effectiveness}

Table~\selfref{overall_cmp} compares LASER with five representative
baselines on 107 hardware bugs, including 12 Easy, 41 Medium, and 54
Hard cases. Results for the LLM-based approaches are averaged over five
independent runs, with the mean Top-$K$ case counts rounded to the
nearest integer for presentation. Table~\selfref{tab:llm_stability}
further reports their run-to-run variability on the Hard cases.

\textbf{Overall localization accuracy.}
Across all 107 bugs, LASER achieves a mean Top-1 accuracy of
\(83.2\%\), corresponding to a rounded mean count of 89 localized bugs.
Its rounded mean Top-3, Top-5, Top-10, and Top-20 counts are 90, 90, 91,
and 94, respectively. LLM Agent is the strongest baseline in terms of
Top-1 accuracy, achieving \(68.2\%\), or approximately 73 localized
bugs. LASER therefore improves Top-1 accuracy by 15.0 percentage points,
corresponding to approximately 16 additional Top-1 localizations.
Compared with Pecker, the recent propagation-aware SBFL baseline, LASER
achieves \(2.78\times\) its Top-1 accuracy (\(83.2\%\) versus
\(29.9\%\)).

LASER also achieves the lowest mean MFR of \(8.1\). In comparison,
Pecker, LLM Agent, Wit-HW, LLM Talk, and Carpel obtain MFR values of
\(27.4\), \(29.7\), \(34.3\), \(43.1\), and \(46.5\), respectively.
Even the best competing MFR, achieved by Pecker, is 3.4\(\times\) that
of LASER. These results show that LASER improves both Top-1 root-cause
identification and the average number of statements that must be
inspected before reaching the actual bug.

The advantage is most pronounced on the Hard sequential designs. LASER
achieves a mean Top-1 accuracy of \(75.9\%\), compared with \(51.9\%\)
for LLM Agent, the strongest Top-1 baseline. This represents an
improvement of 24.0 percentage points, corresponding to approximately
13 additional Top-1 localizations. LASER also localizes \(81.5\%\) of
the Hard bugs within Top-20, compared with \(74.1\%\) for LLM Agent and
\(51.9\%\) for Pecker. Its mean MFR is \(11.9\), substantially lower
than the \(41.4\), \(43.6\), \(47.0\), \(66.9\), and \(73.1\) obtained
by Pecker, LLM Agent, Wit-HW, LLM Talk, and Carpel, respectively. These
results demonstrate the benefit of combining execution-grounded
spectrum evidence with semantic reasoning on sequential designs with
complex state transitions and cross-cycle error propagation.

For the Easy combinational designs, both LASER and LLM Agent achieve
a mean Top-1 accuracy of \(100\%\) and the theoretical minimum MFR of
\(1.0\). For the Medium sequential designs, LASER localizes 36 of the
41 bugs at Top-1, compared with 33 for LLM Agent and 9 for Pecker. Its
mean MFR of \(5.3\) is also substantially lower than the \(16.7\) and
\(19.8\) obtained by Pecker and LLM Agent, respectively. Thus, LASER
matches the strongest baseline on the Easy cases, while its relative
advantage becomes increasingly pronounced on the Medium and Hard
sequential designs.

\textbf{Structural--semantic complementarity.}
The comparison between Pecker and LLM Talk reflects the complementary
ranking characteristics identified in our motivation study. LLM Talk
achieves higher Top-1 accuracy than Pecker
(\(53.3\%\) versus \(29.9\%\)), showing the precision of semantic
reasoning when its interpretation is correct. However, its mean MFR is
\(43.1\), compared with \(27.4\) for Pecker, indicating more severe
long-tail ranking failures. LLM Agent improves the mean Top-1 accuracy
to \(68.2\%\), but its MFR of \(29.7\) remains slightly higher than that
of Pecker. By combining reconstructed spectrum evidence with
constraint-aware semantic reranking, LASER simultaneously increases
Top-1 accuracy to \(83.2\%\) and reduces MFR to \(8.1\). This result
confirms that structural evidence and semantic reasoning provide
complementary benefits rather than serving as interchangeable
localization mechanisms.

\textbf{LLM reasoning stability.}
Table~\selfref{tab:llm_stability} reports the mean and sample standard
deviation of the LLM-based approaches across five independent runs on
the Hard cases. LASER achieves a mean Top-1 accuracy of
\(75.9\% \pm 7.4\%\), compared with \(51.9\% \pm 9.3\%\) for LLM Agent
and \(33.3\% \pm 7.4\%\) for LLM Talk. Its Top-1 variability is
therefore lower than that of LLM Agent and equal to that of LLM Talk,
while its mean accuracy is substantially higher than both.

At Top-5, LASER achieves \(77.8\% \pm 7.4\%\), compared with
\(72.2\% \pm 11.1\%\) for LLM Agent and
\(37.0\% \pm 8.3\%\) for LLM Talk. The difference is more pronounced
for MFR: LASER obtains \(11.9 \pm 1.3\), whereas LLM Agent and LLM Talk
obtain \(43.6 \pm 7.3\) and \(66.9 \pm 6.2\), respectively. 
The lower MFR mean and substantially smaller MFR standard deviation show that
LASER reduces both long-tail ranking errors and their run-to-run
variation.

\begin{table}[t]
\centering
\caption{Localization stability on the 54 Hard cases across five
independent runs. Results are reported as mean \(\pm\) sample standard
deviation.}
\label{tab:llm_stability}
\resizebox{\linewidth}{!}{
\begin{tabular}{l|c|c|c}
\midrule
\textbf{Approach} &
\textbf{Top-1} &
\textbf{Top-5} &
\textbf{MFR} \\
\midrule
\midrule

LLM Talk
    & \(33.3\% \pm 7.4\%\)
    & \(37.0\% \pm 8.3\%\)
    & \(66.9 \pm 6.2\) \\
LLM Agent
    & \(51.9\% \pm 9.3\%\)
    & \(72.2\% \pm 11.1\%\)
    & \(43.6 \pm 7.3\) \\
\textbf{LASER}
    & \(\mathbf{75.9\% \pm 7.4\%}\)
    & \(\mathbf{77.8\% \pm 7.4\%}\)
    & \(\mathbf{11.9 \pm 1.3}\) \\
\midrule
\end{tabular}
}
\end{table}

\subsection{Runtime Analysis}
\label{sec:runtime}

\begin{figure}[t]
\centering
\includegraphics[width=\linewidth]{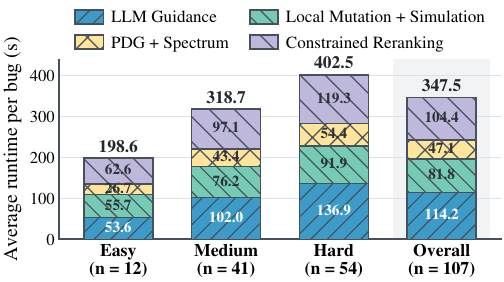}
\caption{Mean per-bug runtime breakdown across the Easy, Medium, Hard,
and overall benchmark categories. The Overall bar is the weighted
average over all 107 bugs. All values are reported in seconds.}
\label{fig:runtime_breakdown}
\end{figure}

\textbf{Runtime measurement.}
We measure the end-to-end wall-clock runtime of LASER and divide it into
four mutually exclusive stages: LLM guidance, local mutation and RTL
simulation, PDG construction and spectrum analysis, and
constraint-aware LLM reranking. The LLM-guidance stage contains the
one-time invocation that produces semantic mutation guidance, while
the final stage contains the constrained root-cause reranking
invocation. Figure~\selfref{fig:runtime_breakdown} reports the mean
per-bug runtime of each stage for the Easy, Medium, and Hard categories,
together with the weighted average over all 107 bugs.

\textbf{Runtime breakdown.}
Across the complete benchmark, LASER requires an average of
\(347.5\)~s (\(5.8\)~min) per bug. LLM guidance and constraint-aware
reranking require \(114.2\)~s and \(104.4\)~s, accounting for
\(32.9\%\) and \(30.0\%\) of the total runtime, respectively. Together,
the two LLM-related stages account for \(62.9\%\) of the end-to-end
runtime. Local mutation and RTL simulation require \(81.8\)~s
(\(23.5\%\)), while PDG construction and spectrum analysis require
\(47.1\)~s (\(13.6\%\)).

As design complexity increases, the average runtime rises from
\(198.6\)~s for Easy cases to \(318.7\)~s for Medium cases and
\(402.5\)~s (\(6.7\)~min) for Hard cases. This increase reflects both
the longer LLM inputs associated with larger RTL designs and the
additional simulation and structural-analysis effort required by more
complex sequential behaviors.

The reported LLM runtimes include API communication, request scheduling,
and server-side inference latency. They therefore depend partly on
network conditions, service load, and the serving backend, rather than
solely on the local computation of LASER. Nevertheless, the measured
results show that LASER completes end-to-end statement-level
localization in an average of \(5.8\)~min per bug and remains within
\(6.7\)~min on average for the Hard sequential cases.

\begin{figure*}[t]
\centering
\includegraphics[width=\linewidth]{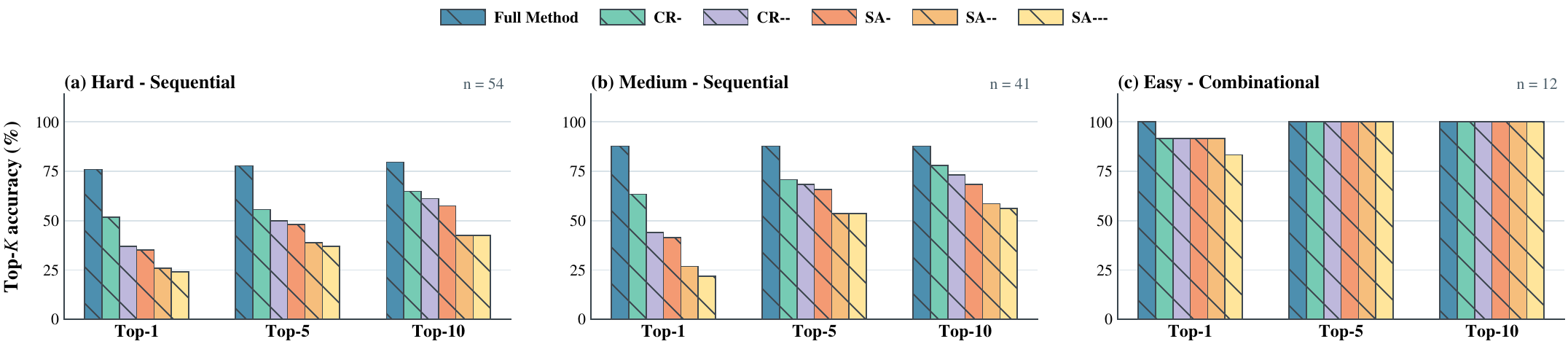}
\caption{Top-$K$ localization accuracy under different ablation
configurations across the three benchmark categories. Higher is better.}
\label{fig:ablation_topk}
\end{figure*}

\begin{figure}[t]
\centering
\includegraphics[width=\linewidth]{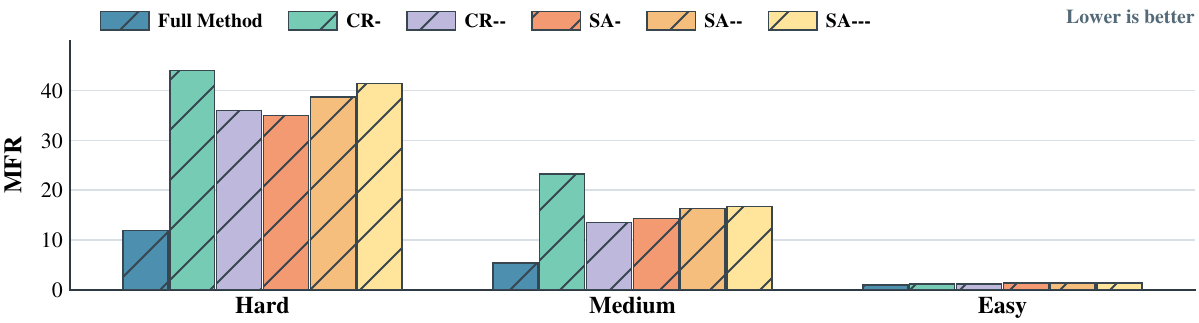}
\caption{Mean first rank under different ablation configurations across
the three benchmark categories. Lower is better.}
\label{fig:ablation_mfr}
\end{figure}

\subsection{Ablation Study}
\label{sec:ablation}

\textbf{Ablation setup.}
We evaluate the two key techniques of LASER:
LLM-guided spectrum augmentation and constraint-aware
buggy-statement reasoning. The evaluation covers all 107 bugs.

Table~\ref{tab:ablation_configurations} summarizes the six
configurations. The prefixes \texttt{CR} and \texttt{SA} stand for
\emph{Constraint-aware Reasoning} and \emph{Spectrum Augmentation},
respectively. All configurations start from the same available
bug-revealing test $\mathbf{x}_0$. Local mutation refers to the locally implemented heuristic engine that modifies $\mathbf{x}_0$ and generates witness candidates. LLM guidance specifies preferred cycles, signals, mutation operations, and preservation requirements, which are parsed into a configuration for the local mutator. 
For a fair comparison, all configurations that enable local mutation use the same mutation-and-simulation budget, set to $B=100$.

\begin{table}[h]
\centering
\caption{Ablation configurations and enabled components. The prefixes \texttt{CR} and \texttt{SA} stand for
\emph{Constraint-aware Reasoning} and \emph{Spectrum Augmentation},
respectively, and denote the corresponding groups of ablation
configurations.}
\label{tab:ablation_configurations}

\setlength{\tabcolsep}{2.8pt}
\renewcommand{\arraystretch}{1.12}

\resizebox{\columnwidth}{!}{
\begin{tabular}{lccccc}
\toprule
\textbf{Configuration} &
\shortstack{\textbf{Local}\\\textbf{Mutation}} &
\shortstack{\textbf{LLM}\\\textbf{Guidance}} &
\shortstack{\textbf{Spectrum}\\\textbf{Reconstruction}} &
\shortstack{\textbf{LLM}\\\textbf{Reranking}} &
\shortstack{\textbf{Spectrum}\\\textbf{Constraint}} \\
\midrule

\textbf{Full LASER} (\texttt{Full})
    & \textbf{On} & \textbf{On} & \textbf{On}
    & \textbf{On} & \textbf{On} \\

No Constraint (\texttt{CR-})
    & On & On & On & On & Off \\

Spectrum Only (\texttt{CR--})
    & On & On & On & Off & Off \\

No Reconstruction (\texttt{SA-})
    & On & On & Off & Off & Off \\

Unguided Mutation (\texttt{SA--})
    & On & Off & Off & Off & Off \\

No Mutation (\texttt{SA---})
    & Off & Off & Off & Off & Off \\

\bottomrule
\end{tabular}
}
\end{table}

Within the \texttt{CR} group, \texttt{CR-} removes the spectrum
constraint while retaining LLM-based semantic reranking, and
\texttt{CR--} further removes reranking. Thus, the final result of
\texttt{CR--} is produced solely by SBFL, although LLM guidance remains
enabled during spectrum augmentation.

The \texttt{SA} group progressively ablates spectrum augmentation from
\texttt{CR--}. Specifically, \texttt{SA-} disables spectrum
reconstruction and applies SBFL directly to the complete, unpruned
cycle-level traces. \texttt{SA--} additionally removes LLM guidance and
uses semantics-agnostic local mutation, while \texttt{SA---} removes
local mutation and constructs the spectrum solely from the original
bug-revealing test.
Figs.~\ref{fig:ablation_topk} and~\ref{fig:ablation_mfr}
report the Top-1, Top-5, and Top-10 localization accuracies
and MFR, respectively.

\textbf{Effect of constraint-aware buggy-statement reasoning.}
The \texttt{CR} configurations progressively evaluate the two
components of this reasoning stage: LLM-based semantic reranking and
the spectrum constraint.

\begin{itemize}
    \item \textit{LLM-based reasoning
    (\texttt{CR--} vs.\ \texttt{CR-}).}
    \texttt{CR-} adds LLM-based semantic reranking to the reconstructed
    spectrum ranking produced by \texttt{CR--}. As shown in Fig.~\ref{fig:ablation_topk}, this improves Top-1 accuracy by 14.9 percentage points on the Hard designs.
    But this also increases MFR by 8.2, from 35.7 to 43.9.
    Thus, semantic reasoning can promote the buggy statement when its
    interpretation is correct, but may move it far down the ranking
    when the reasoning fails.

    \item \textit{Spectrum constraint
    (\texttt{CR-} vs.\ \texttt{Full}).}
    \texttt{Full} further constrains LLM-based reranking using the
    spectrum evidence. This consistently improves both Top-$K$ accuracy
    and MFR.
    As shown in Figs.~\ref{fig:ablation_topk} and~\ref{fig:ablation_mfr}, on the Hard designs, this improves Top-1 accuracy by 24.0 percentage points, from 51.9\% to 75.9\%, and it also reduces MFR by 32.0, from 43.9 to 11.9.
    Similar trends are observed on
    Medium designs, while the Easy cases are already close to
    saturation.
\end{itemize}

Overall, the spectrum constraint is critical to stabilizing LLM reasoning.
These results demonstrate that combining SBFL constraints with LLM reasoning substantially improves Top-$K$ localization accuracy  while providing a more stable ranking.

\textbf{Effect of LLM-guided spectrum augmentation.}
The central innovation evaluated by the \texttt{SA} configurations is
LLM-guided local mutation. Rather than directly modifying test vectors,
the LLM produces structured guidance that configures the local mutation
engine. The three configurations form a controlled progression from the
original bug-revealing test, to unguided local mutation, and finally to
LLM-guided local mutation.

\begin{itemize}
    \item \textit{LLM-guided local mutation
    (\texttt{SA--} vs.\ \texttt{SA-}).}
    Both configurations use the same local mutation engine and apply
    SBFL to the same type of complete, unpruned cycle-level traces. The only difference is that \texttt{SA-} configures the mutator using
    structured guidance produced by the LLM.
    As shown in Fig.~\ref{fig:ablation_topk}, on the Hard designs, LLM guidance improves Top-1 accuracy by 9.3 percentage points, from 25.9\% to 35.2\%, and Top-10 accuracy by 14.8 percentage points, from 42.6\% to 57.4\%. On the Medium designs, it improves Top-1 accuracy by 14.7 percentage points, from 26.8\% to 41.5\%, and Top-10 accuracy by 9.8 percentage points, from 58.5\% to 68.3\%. Fig.~\ref{fig:ablation_mfr} further shows that LLM guidance reduces MFR on both categories. These results demonstrate that semantic guidance makes local mutation more effective by focusing it on failure-relevant cycles, signals, operations, and input regions.

    \item \textit{Unguided local mutation
    (\texttt{SA---} vs.\ \texttt{SA--}).}
    \texttt{SA---} constructs the spectrum using only the original
    bug-revealing test, whereas \texttt{SA--} additionally performs
    semantics-agnostic local mutation. The resulting improvement shows
    that local mutation provides useful execution diversity. However,
    its gains are smaller than those obtained by \texttt{SA-},
    indicating that mutation alone cannot reliably direct exploration
    toward bug-relevant behaviors.
\end{itemize}

As an additional observation, comparing \texttt{SA-} with
\texttt{CR--} shows that spectrum reconstruction provides a moderate
further improvement by removing post-mismatch execution and retaining
cycle-level evidence more closely related to the first observed
failure. Nevertheless, the main improvement within spectrum
augmentation comes from LLM-guided local mutation.

Overall, local mutation broadens execution coverage, LLM guidance
focuses this exploration on bug-relevant behaviors, and spectrum
reconstruction refines the resulting execution evidence. Combined with
spectrum-constrained semantic reranking, these components produce the
largest improvements on complex sequential designs.

%% file: doc/conclusion.tex
\section{Limitations and Future Work}
\label{sec:limit}

LASER currently relies on a hosted LLM API. Its wall-clock runtime and
exact outputs may therefore be affected by network conditions, service
load, and model-version updates. Although all configurations use the
same model settings and evaluation protocol, locally deployed models could further reduce
service-dependent latency. Future work will investigate lightweight,
domain-adapted models that better balance localization accuracy,
runtime, and deployment cost.

LASER also builds its initial suspiciousness ranking upon an existing
propagation-aware SBFL method. Although this method provides stable,
execution-grounded evidence, long activation and propagation paths in
complex sequential circuits may introduce irrelevant execution
information or assign similar suspiciousness scores to structurally
related statements. Developing more accurate and efficient temporal
spectrum analysis, and integrating it more tightly with semantic
reasoning, could further improve localization performance.

\section{Conclusion}
\label{sec:conclusion}

This paper presents LASER, a framework that combines spectrum-based
analysis with LLM semantic reasoning for RTL bug localization. LASER
introduces LLM-guided spectrum augmentation, which leverages semantic
guidance to steer heuristic mutation of an available bug-revealing test
and construct informative execution spectra. It further introduces
constraint-aware buggy-statement reasoning, which uses spectrum evidence
to guide LLM-based semantic reranking.
Across 107 combinational and sequential RTL bugs, LASER achieves a
Top-1 accuracy of \(83.2\%\) and an MFR of \(8.1\). It improves Top-1
accuracy by \(15.0\) percentage points over the LLM Agent baseline and
achieves \(2.78\times\) the Top-1 accuracy of the recent SBFL baseline.
These results demonstrate that combining LLM semantics with
execution-grounded spectrum evidence enables more precise and reliable
RTL bug localization.

\section*{Acknowledgment}

The authors used ChatGPT (OpenAI) solely to improve the English
expression and readability of the manuscript. All generated text was
reviewed and revised by the authors, who take full responsibility for
the scientific content and conclusions of this work.